\documentclass[sigconf,10pt,nonacm]{acmart}

\setcopyright{none}
\renewcommand\footnotetextcopyrightpermission[1]{}

\usepackage{booktabs}
\usepackage{siunitx}

\usepackage{float}
\usepackage{multirow}
\usepackage{algorithm}
\usepackage{algpseudocode}
\usepackage{graphicx}

\usepackage{microtype}
\title{Joint Runtime Optimization of Expert Count and Precision for Efficient On-Device MoE Inference}

\author{Changjo Lee}
\affiliation{
  \institution{Kyungpook National University}
  \city{Daegu}
  \country{Republic of Korea}
}
\email{changjo3042@knu.ac.kr}

\author{Suhwan Kim}
\affiliation{
  \institution{Kyungpook National University}
  \city{Daegu}
  \country{Republic of Korea}
}
\email{dmstjdtngh1@knu.ac.kr}

\author{Myeonggyun Han}
\affiliation{
  \institution{Kyungpook National University}
  \city{Daegu}
  \country{Republic of Korea}
}
\email{mhan@knu.ac.kr}

\makeatletter
\let\hyxmp@parse@acmart\relax
\makeatother

\begin{document}

\begin{abstract}

Mixture-of-Experts (MoE) models offer high model capacity
with relatively low computation per token, making them
attractive for on-device large language model inference.
However, their large memory footprint necessitates expert
offloading on memory-constrained devices, where storage I/O
remains a major bottleneck despite caching and prefetching.
Existing approaches reduce expert weight demand through
expert skipping and mixed-precision quantization, but
largely leave the input-dependent trade-off between expert
count and precision underexplored at runtime.

We present an on-device MoE inference system
that jointly optimizes expert count and per-expert precision
for each token and MoE layer under a shared average bit
budget. Our system employs calibration-aware error
prediction to evaluate candidate configurations without
executing their experts, and combines phase-aware
sensitivity estimation with online budget control to
adaptively allocate bits across tokens and layers.
Experiments with Qwen3-30B-A3B on Jetson Orin Nano
and Google Pixel 11 demonstrate
2.45--4.15$\times$ decoding speedups and reduces decoding
energy per token by 49.9--73.8\% compared with uniform
4-bit quantization, while limiting average accuracy loss
to 1.31--3.02 percentage points relative to BF16.
Compared with dynamic precision allocation using
empirically optimized fixed expert counts, our approach
achieves 2.52--5.20 percentage points higher average
accuracy across four benchmarks at matched bit budgets
and faster inference at comparable accuracy.
Compared with MoE-APEX, a recent state-of-the-art expert
offloading system with adaptive expert precision and
skipping, our system achieves an average decoding
speedup of 2.25$\times$ across both devices with only
a 1.44 percentage point reduction in generation
benchmark accuracy.

\end{abstract}

\maketitle
\hypersetup{pdfcreator={LaTeX}}
\thispagestyle{plain}
\pagestyle{plain}

\section{Introduction}
\label{sec:introduction}

\begin{figure}[t]
  \centering
  \includegraphics[width=\columnwidth]{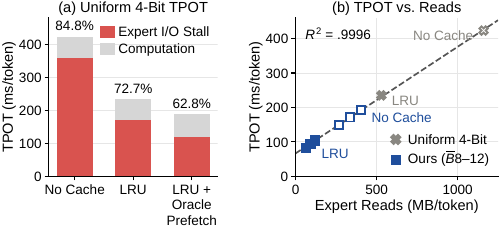}
  \caption{Expert I/O bottleneck on Jetson Orin Nano:
(a) TPOT breakdown and (b) TPOT versus expert reads.}
  \label{fig:io-stall}
  \Description{TPOT breakdown under different
  caching and prefetching policies, and the relationship
  between expert weight volume read from storage and
  TPOT.}
\end{figure}

Mixture-of-Experts (MoE) models scale the capacity of
large language models (LLMs) while limiting computation
by activating only a small subset of experts for each
token~\cite{fedus2022switch,jiang2024mixtral,yang2025qwen3,shazeer2017moe,lepikhin2021gshard}.
This property makes MoE models attractive for on-device
LLM inference.
However, their large memory footprint often exceeds the
available memory capacity of mobile devices, necessitating
expert weight transfers from secondary storage and making
storage I/O a major performance
bottleneck~\cite{yi2025edgemoe,zhu2026remoe}.

Existing systems employ expert caching and prefetching
to mitigate this bottleneck
~\cite{xue2024moe,song2024promoe,liu2026step}.
However, their effectiveness is constrained by limited
memory capacity and opportunities to overlap I/O with
computation.
Figure~\ref{fig:io-stall}(a) shows that expert I/O stalls
account for 84.8\% of the decoding latency of
Qwen3-30B-A3B on Jetson Orin Nano with 4-bit expert
weights.
This proportion remains at 72.7\% with expert caching
and 62.8\% even with one-layer-ahead oracle prefetching.
Figure~\ref{fig:io-stall}(b) further shows a nearly linear
relationship between decoding latency and expert weight
volume read from storage without prefetching.
These results motivate reducing the required expert
weight volume itself, complementing existing caching
and prefetching techniques.

Two approaches to reducing expert weight volume are
expert skipping
~\cite{lu2024notall,zhong2024adapmoe,liu2026alloc}
and mixed-precision quantization
~\cite{duanmu2025mxmoe,kim2026dpamoe,tang2026moeapex}.
The former reduces the number of activated experts,
while the latter reduces the weight size of individual
experts.
Although recent studies also combine these two approaches
~\cite{huang2025mcmoe,chen2025eacmoe,huang2026dymoe,
chen2026proquant}, they largely rely on offline
optimization or predefined policies, leaving the
input-dependent trade-off between expert count and
precision underexplored at runtime.

\textbf{Our key insight is that expert count and precision
should be jointly optimized at runtime under a shared
bit budget.}
For example, executing three experts at precisions of
4, 3, and 3 bits requires the same nominal expert weight
volume as executing five experts at 2-bit precision.
Despite their identical bit costs, these configurations
can have substantially different effects on model quality.
Moreover, the preferable configuration varies across
tokens and layers.
Our characterization shows that joint optimization
preserves model quality better than precision-only
optimization under the same bit budget
(\S\ref{sec:obs1}).

Realizing this opportunity introduces two key challenges.
First, the system must efficiently compare configurations
with different expert counts and precisions.
Expert skipping and quantization introduce different
approximation errors, while output calibration
~\cite{kim2026distribution} can change the relative
effectiveness of configurations.
The system must therefore predict post-calibration
errors without loading or executing candidate experts.
Second, the system must allocate a shared bit budget
across tokens and layers with heterogeneous error
sensitivities, while making online decisions without
knowledge of future generated tokens.

To address these challenges, we present
an on-device MoE inference
system that jointly optimizes expert count and
per-expert precision for each token and MoE layer
under a shared average bit budget.
Our system integrates quality-aware configuration
selection with adaptive bit allocation to reduce
expert weight demand while preserving model quality.

This paper makes the following contributions:
\begin{itemize}
    \item We characterize the expert I/O bottleneck in
    on-device MoE inference, revealing the input-dependent
    trade-off between expert count and precision and
    heterogeneous error sensitivities across tokens,
    layers, and inference phases.

    \item We design a quality-aware runtime
    co-optimization system that jointly selects expert
    count and per-expert precision by predicting
    post-calibration errors without executing candidate
    experts. Our system adaptively allocates bits through
    phase-aware sensitivity estimation and online budget
    control.

    \item We implement our system on top of llama.cpp
    for CPU- and GPU-based mobile execution, supporting
    efficient mixed-precision execution and weight sharing
    during prefill.

    \item We evaluate the effectiveness of joint runtime optimization on Jetson Orin Nano and
    Google Pixel 11. Compared with dynamic precision
    allocation using empirically optimized fixed expert
    counts, our system improves accuracy by 5.61~pp
    on average over GSM8K and MBPP at matched budgets
    $\bar{B}=8,10,12$, and reduces decoding latency by
    25.0\% on average at comparable accuracy. Compared with
    MoE-APEX~\cite{tang2026moeapex}, we achieve
    an average decoding speedup of 2.25$\times$ and
    50.7\% lower decoding energy per token, with only
    a 1.44 pp accuracy reduction.
\end{itemize}

\section{Background and Motivation}
\label{sec:background}

\subsection{MoE Inference on Memory-Constrained Devices}
\label{sec:background:moe}

MoE models activate only a subset of experts for each token~\cite{fedus2022switch,jiang2024mixtral}. Given a hidden state $x$, an MoE layer computes a weighted sum of the top-$K$ experts:

\begin{equation}
  y = \sum_{e \in \mathcal{E}_K(x)} g_e E_e(x),
  \label{eq:moe-output}
\end{equation}
where $\mathcal{E}_K(x)$ denotes the selected experts,
$g_e$ is the normalized routing weight of expert $e$,
and $E_e(x)$ is its output.
For example, Qwen3-30B-A3B~\cite{yang2025qwen3}
contains 128 experts in each of its 48 MoE layers
but activates only eight experts per token.

Despite sparse activation, all expert weights must remain accessible. Memory-constrained devices therefore offload weights to host memory or secondary storage~\cite{eliseev2023fast,yi2025edgemoe,cao2025moelightning}. Repeated weight transfers dominate decoding latency~\cite{kamahori2025fiddler,zhang2025daop}, even with caching and prefetching~\cite{xue2024moe,song2024promoe,liu2026step} (Figure~\ref{fig:io-stall}).

\subsection{Expert Count--Precision Trade-off}
\label{sec:obs1}

Expert skipping~\cite{lu2024notall,zhong2024adapmoe,liu2026alloc} and mixed-precision quantization~\cite{duanmu2025mxmoe,kim2026dpamoe,tang2026moeapex} reduce weight volume along different dimensions. Fewer high-precision experts preserve numerical fidelity but discard expert contributions; more low-precision experts retain more contributions but introduce greater quantization errors.

We represent an expert configuration as
$c=(K,n_4,n_3,n_2,n_1)$, where $K$ is the number
of activated experts and $n_b$ is the number of
experts executed at $b$-bit precision,
$b\in\{1,2,3,4\}$, satisfying
$K=\sum_{b=1}^{4}n_b$.
Each configuration retains the top-$K$ experts
and renormalizes their routing weights.
Following prior work~\cite{kim2026dpamoe},
we assign bit-widths to individual experts based
on gate-weighted quantization errors.

For equal-sized experts within a layer, nominal weight volume is proportional to the configuration's \emph{bit cost}:

\begin{equation}
  \mathrm{bits}(c)
  = \sum_{b=1}^{4} b\,n_b,
  \label{eq:nominal-bit-sum}
\end{equation}
excluding metadata and cache effects. For example, $(3,1,2,0,0)$ and $(5,0,0,5,0)$ both cost 10 bits. We denote a fixed token--layer budget by $B$ and a shared average budget by $\bar{B}$.

\paragraph{Experimental setup.}
We use Qwen3-30B-A3B with 1--4-bit HQQ expert weights~\cite{hqq2023} (group size 128) and BF16 elsewhere. Four C4~\cite{raffel2020t5} documents (8,192 tokens) provide calibration data, and 512 additional training documents provide expert statistics. Quality is measured by teacher-forced KL divergence from BF16~\cite{dutta2024accuracy}, averaged over tokens and then over 32 held-out C4 documents. Unless specified, we study decoding without separate prefill at $B=10$ or $\bar{B}=10$.

\paragraph{Benefits of joint optimization.}
We compare \emph{Precision-only}, which adapts precision at the best fixed expert count ($K=3$), with \emph{Joint}, which adapts both count (1--8) and precision (1--4 bits). To isolate the optimization opportunity from prediction accuracy, both minimize post-calibration output error (\S\ref{sec:obs2}) using actual expert outputs. At $B=10$, Joint reduces KL divergence from 0.2743 to 0.2376 (13.4\%).

\noindent\textbf{Observation 1.}
\textit{Jointly optimizing expert count and precision
improves model quality over precision-only
optimization under the same bit budget.}

\subsection{Impact of Calibration on Configuration Selection}
\label{sec:obs2}

A natural configuration selection metric is the squared error between the original output $y$ and the approximated output $z_c$:

\begin{equation}
  E(c) = \lVert z_c-y \rVert_2^2.
  \label{eq:uncalibrated-error}
\end{equation}
However, minimizing this error does not necessarily
lead to better end-to-end model quality.

\begin{figure}[t]
  \centering
  \includegraphics[width=\columnwidth]
    {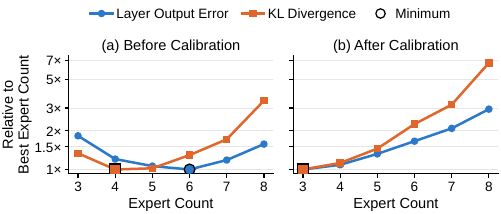}
  \caption{Layer-output error and KL divergence before
  and after calibration ($B=10$), normalized to their
  respective minima.}
  \label{fig:ksweep}
  \Description{Layer-output error and KL divergence
  across expert counts at a bit budget of 10,
  with and without output calibration.}
\end{figure}

\paragraph{Mismatch between output error and model quality.}
Figure~\ref{fig:ksweep} shows that uncalibrated layer-output error (geometric mean) is minimized at $K=6$, but KL divergence at $K=4$. Increasing $K$ from four to six raises KL divergence from 0.4869 to 0.6296 despite reducing output error.

\paragraph{Configuration-dependent effects of calibration.}
Expert skipping and routing weight renormalization
systematically shift the distribution of MoE layer
outputs.
Following prior work~\cite{kim2026distribution},
we mitigate these shifts using a per-dimension
affine transformation for each layer $l$ and
configuration $c$:
\begin{equation}
  M_{l,c}(z_c)
  = a_{l,c} \odot z_c + d_{l,c},
  \label{eq:output-calib}
\end{equation}
where $a_{l,c}$ and $d_{l,c}$ are fitted offline
to align the per-dimension mean and variance
of the approximated output with those of the
original output.
The resulting post-calibration error is
\begin{equation}
  E_M(c) = \lVert M_{l,c}(z_c)-y \rVert_2^2.
  \label{eq:calibrated-error}
\end{equation}

Calibration reduces geometric mean output error by 69.2\% at $K=3$, but only 6.6\% at $K=6$. After calibration, both output error and KL divergence are minimized at $K=3$ (Figure~\ref{fig:ksweep}).

\begin{table}[t]
  \centering
  \caption{Impact of calibration-aware configuration
  selection ($B=10$).}
  \label{tab:obs2-select}
  \begin{tabular*}{\columnwidth}{@{\extracolsep{\fill}}lcccc@{}}
    \toprule
    \shortstack[l]{Error Used\\for Selection} & Calibration
      & \shortstack{Average\\$K$} & \shortstack{1-Bit\\(\%)} & KL \\
    \midrule
    Pre-Calibration  & No  & 5.43 & 59 & 0.4546 \\
    Pre-Calibration  & Yes & 5.44 & 59 & 0.4077 \\
    Post-Calibration & Yes & 3.31 & 5
      & \textbf{0.2376} \\
    \bottomrule
  \end{tabular*}
\end{table}

\paragraph{Implications for configuration selection.}
Table~\ref{tab:obs2-select} shows that calibration after selection reduces KL divergence from 0.4546 to 0.4077. Selecting by post-calibration error further reduces it to 0.2376 (41.7\%), lowering average $K$ from 5.44 to 3.31 and 1-bit usage from 59\% to 5\%. However, directly measuring post-calibration errors requires expert execution, undermining I/O savings.

\noindent\textbf{Observation 2.}
\textit{Output calibration changes the relative
effectiveness of expert configurations.
Effective configuration selection therefore
requires estimating post-calibration errors
before expert execution.}

\subsection{Heterogeneous Error Sensitivity}
\label{sec:obs3}

Equal approximation errors can have different impacts on model quality across tokens and layers, making uniform bit allocation suboptimal~\cite{kwon2025dpllm}.

We measure Fisher-based sensitivity~\cite{li2021brecq} to
perturbations in intermediate hidden states.
Let $h_{t,l}$ denote the output hidden state
of layer $l$ at token $t$.
We estimate its sensitivity as
\begin{equation}
  F_{t,l}
  = \frac{1}{R}
    \sum_{r=1}^{R}
    \left\lVert
      \nabla_{h_{t,l}} \mathcal{L}^{(r)}
    \right\rVert_2^2,
  \label{eq:fisher-sensitivity}
\end{equation}
where $\mathcal{L}^{(r)}$ is the cross-entropy
loss for the $r$-th set of target labels sampled
from the original BF16 model's output distribution~\cite{kunstner2019fisher}.
We use $R=16$ samples and compute the average
layer sensitivity $\bar{F}_l$ by averaging
$F_{t,l}$ over the tokens in the four C4 calibration documents.

\begin{figure}[t]
  \centering
  \includegraphics[width=\columnwidth]
    {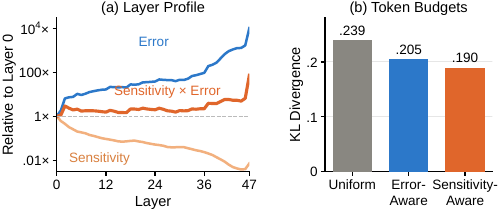}
\caption{Heterogeneous error sensitivity:
(a) layer-wise error and sensitivity relative to
layer 0 ($K=3$, $B=10$);
(b) token-level bit redistribution ($\bar{B}=10$).}
  \label{fig:sensitivity}
  \Description{Layer-wise variations in output error
  and sensitivity, and KL divergence under uniform,
  error-aware, and sensitivity-aware bit allocation
  at an average bit budget of 10.}
\end{figure}

\paragraph{Layer-level heterogeneity.}
Figure~\ref{fig:sensitivity}(a) shows that layer 46 has approximately 1,695 times the output error of layer 0 but only $1/257$ of its sensitivity ($K=3$, $B=10$). Neither error nor sensitivity alone captures the quality impact; their product provides a proxy~\cite{dong2020hawqv2}.

\paragraph{Token-level heterogeneity.}
Figure~\ref{fig:sensitivity}(b) compares uniform token budgets with redistribution based on output error alone or sensitivity-weighted error. At $\bar{B}=10$, KL divergence decreases from 0.239 to 0.205 and 0.190, respectively (20.8\% reduction over uniform).\footnote{The baseline KL differs slightly from Observation~1 because this experiment uses an approximate output-error score.} Runtime allocation must estimate sensitivity without backward passes and regulate cumulative bit usage without knowing future tokens.

\noindent\textbf{Observation 3.}
\textit{Approximation error and sensitivity vary
substantially across tokens and layers.
Sensitivity-aware bit redistribution offers
opportunities to improve model quality under
a shared average bit budget.}

\subsection{Phase-Specific Error Sensitivity}
\label{sec:obs4}

Unlike decode, prefill processes known prompt tokens~\cite{patel2024splitwise,zhong2024distserve}. Only the final prompt prediction initiates generation; intermediate representations influence subsequent predictions through attention and the KV cache.

\paragraph{Direct and attention-mediated sensitivity.}
Hidden states affect predictions at the same position (direct path) and subsequent positions (attention-mediated path)~\cite{wu2024plan,rofin2026useless}. We isolate direct-path sensitivity by blocking cross-position gradients through subsequent attention keys and values, and define:

\begin{equation}
  r_l =
  \frac{\sum_t F^{\mathrm{direct}}_{t,l}}
       {\sum_t F_{t,l}},
  \label{eq:direct-path-ratio}
\end{equation}
where $F^{\mathrm{direct}}_{t,l}$ denotes
sensitivity measured with cross-position
gradient propagation blocked.
This ratio measures the relative magnitude
of direct-path sensitivity rather than an
additive decomposition of total sensitivity.

\begin{figure}[t]
  \centering
  \includegraphics[width=\columnwidth]
    {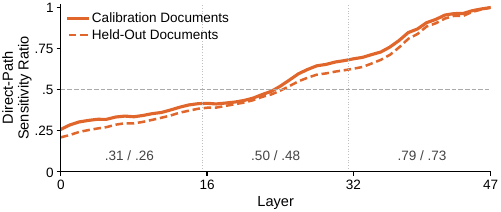}
  \caption{Direct-path sensitivity ratio across layers.}
  \label{fig:ownpath}
  \Description{Direct-path sensitivity ratios across
  48 MoE layers for calibration and held-out
  documents. Both curves increase with layer depth.}
\end{figure}

Figure~\ref{fig:ownpath} shows that the ratio rises from 30.7\% in the first 16 layers to 78.7\% in the last 16 layers (26.0\% to 73.3\% on 32 held-out GSM8K, MMLU, MBPP, and C4 documents). Conventional sensitivity thus emphasizes predictions of known prompt tokens. Removing only the direct path is insufficient because attention also affects later prompt predictions; prefill sensitivity should instead target subsequent generation.

\noindent\textbf{Observation 4.}
\textit{Conventional sensitivity estimates account
for predictions of known prompt tokens.
Prefill bit allocation should instead prioritize
the preservation of representations that affect
subsequent generation.}

\section{Design}
\label{sec:design}

\subsection{System Overview}
\label{sec:overview}

\begin{figure*}[t]
  \centering
  \includegraphics[width=\textwidth]
    {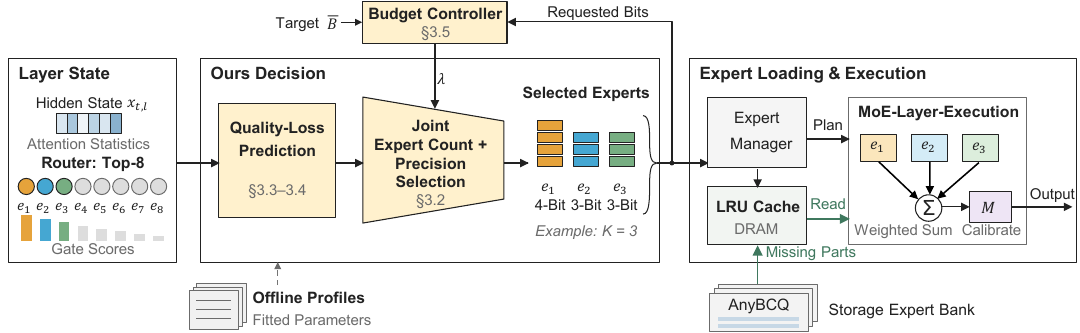}
  \caption{Overview of our system during
  autoregressive decoding.}
  \label{fig:system-overview}
  \Description{System architecture showing quality-loss
  prediction, joint configuration selection, budget
  control, and storage-backed expert execution.}
\end{figure*}

Figure~\ref{fig:system-overview} illustrates the architecture of our system for Qwen3-30B-A3B. At each token and MoE layer, it predicts configuration quality loss from hidden states, routing scores, and attention statistics without executing candidate experts (\S\ref{sec:error-prediction}--\S\ref{sec:sensitivity-weighting}). It balances quality loss against bit cost (\S\ref{sec:joint-optimization}), adjusting the bit-cost weight according to cumulative usage (\S\ref{sec:budget-control}).

In the Jetson implementation, the CPU retrieves selected weight parts from DRAM or storage, and the GPU executes experts, aggregates outputs, and applies configuration-specific calibration. Prefill additionally exploits joint prompt allocation and weight sharing. Selection is independent of cache residency, and offline predictors, sensitivity profiles, and calibration parameters are reused across budgets. Algorithm~\ref{alg:overall} summarizes the workflow.

\subsection{Joint Configuration Selection}
\label{sec:joint-optimization}

\paragraph{Optimization objective.}
Let $c_{t,l}$ denote the configuration selected for
token $t$ at MoE layer $l$, and let $\mathcal{D}$
denote the set of token--layer decisions during inference.
Given a target average bit budget $\bar{B}$,
our system minimizes the estimated quality loss:

\begin{equation}
  \begin{aligned}
    \min_{\{c_{t,l}\}} \quad
      & \sum_{(t,l)\in\mathcal{D}} L_{t,l}(c_{t,l}) \\
    \mathrm{s.t.} \quad
      & \sum_{(t,l)\in\mathcal{D}}
        \mathrm{bits}(c_{t,l})
        \leq |\mathcal{D}|\bar{B},
  \end{aligned}
  \label{eq:joint-objective}
\end{equation}

where $L_{t,l}(c)$ denotes the estimated quality loss
and $\mathrm{bits}(c)$ is the nominal bit cost defined
in Eq.~\eqref{eq:nominal-bit-sum}.

To make configuration decisions online, our system
relaxes the global budget constraint using a dynamically
adjusted bit-cost weight $\lambda$:

\begin{equation}
  c^\star_{t,l}
  =
  \arg\min_{c\in\mathcal{C}}
  \left[
    \underbrace{
      F_{t,l}^{\mathrm{eff}} w_{t,l}\hat{E}_M(c)
    }_{L_{t,l}(c)}
    +
    \lambda\,\mathrm{bits}(c)
  \right],
  \label{eq:joint-score}
\end{equation}

where $\hat{E}_M(c)$ is the predicted post-calibration
error, $F_{t,l}^{\mathrm{eff}}$ is the phase-specific
layer sensitivity (\S\ref{sec:sensitivity-weighting}),
and $w_{t,l}$ is the relative token importance.
This formulation enables flexible bit allocation
across tokens and layers according to their expected
quality benefits.

\paragraph{Candidate configurations.}
Observations~1 and~2 favor three to five experts and higher precisions. We therefore consider 80 configurations with two to six experts and 2--4-bit precisions, spanning bit costs of 4--24.

\paragraph{Expert and precision assignment.}
\label{sec:precision-assignment}

For each candidate configuration, we retain
the top-$K$ experts and renormalizes their routing
weights.
Following DPA-MoE~\cite{kim2026dpamoe}, it assigns
individual bit-widths by minimizing the gate-weighted
quantization error:

\begin{equation}
  \mathbf{b}^{\star}(c)
  =
  \arg\min_{\mathbf{b}\in\mathcal{A}(c)}
  \sum_{e\in\mathcal{E}_K(x)}
    \tilde{g}_e^{\,2}
    \hat{s}_{l,e}(b_e),
  \label{eq:precision-assignment}
\end{equation}

where $\mathcal{A}(c)$ contains assignments satisfying
the precision counts of $c$, $\tilde{g}_e$ is the
renormalized routing weight, and $\hat{s}_{l,e}(b_e)$
is the offline-profiled mean squared quantization error.
We then evaluate the resulting assignments
across candidate configurations using
Eq.~\eqref{eq:joint-score}, jointly determining
expert count and precision.

\subsection{Calibration-Aware Error Prediction}
\label{sec:error-prediction}

Following Observation~2, our system extends expert-count-based calibration~\cite{kim2026distribution} to each layer and configuration, capturing shifts from both skipping and quantization. It predicts $E_M(c)$ (Eq.~\eqref{eq:calibrated-error}) before loading experts.

\paragraph{Structured error prediction.}
Let $z_K^{\mathrm{FP}}$ denote the output of the retained
top-$K$ experts at full precision, and $y$ denote the
original full-precision MoE output.
Using the affine transformation $M_{l,c}$,
we decompose the post-calibration error
vector as

\begin{equation}
  \begin{aligned}
    M_{l,c}(z_c)-y &= T+Q,\\
    T &= M_{l,c}(z_K^{\mathrm{FP}})-y,\\
    Q &= a_{l,c}\odot
         (z_c-z_K^{\mathrm{FP}}),
  \end{aligned}
  \label{eq:error-decomposition}
\end{equation}

where $T$ captures the combined effects of expert
skipping, routing weight renormalization, and
calibration, while $Q$ captures the additional
quantization error of retained experts.

The predictor estimates $T$ using offline-profiled
mean expert outputs $\mu_{l,e}$.
For $Q$, it uses a low-rank ridge regression
$\hat{\delta}_{l,e,b}(x)$ that predicts the
quantization error vector from a low-dimensional
projection of the current input.
The resulting estimates are

\begin{equation}
  \begin{aligned}
    m_T = {}&
      a_{l,c}\odot
      \sum_{e\in\mathcal{E}_K(x)}
        \tilde{g}_e\mu_{l,e}
      +d_{l,c}\\
      &-
      \sum_{e\in\mathcal{E}_8(x)}
        g_e\mu_{l,e},\\
    m_Q = {}&
      a_{l,c}\odot
      \sum_{e\in\mathcal{E}_K(x)}
        \tilde{g}_e
        \hat{\delta}_{l,e,b_e}(x).
  \end{aligned}
  \label{eq:predicted-error-components}
\end{equation}

The structured post-calibration error estimate is

\begin{equation}
  q_M(c)
  =
  \left\lVert m_T+m_Q\right\rVert_2^2
  +v_T+v_Q,
  \label{eq:base-score}
\end{equation}

where $v_T,v_Q$ are offline estimates of squared residual norms, assuming zero-mean, uncorrelated residuals. The vector sum captures skipping--quantization interactions. We compute it in a low-dimensional output subspace and reuse input projections across configurations.

\paragraph{Lightweight score correction.}
To further improve prediction accuracy, we
refine the structured estimate using a lightweight
layer-specific MLP:

\begin{equation}
  \hat{E}_M(c)
  =
  q_M(c)
  \exp\left[
    h_l\left(
      p_l(x),g,\phi_c,\log q_M(c)
    \right)
  \right],
  \label{eq:score-correction}
\end{equation}

where $p_l(x)$ is the projected input, $g$ contains
the normalized routing weights, and $\phi_c$ encodes
the configuration and its precision assignment.

The MLP is trained offline to predict
$\log(E_M(c)/q_M(c))$, learning a multiplicative
correction to $q_M(c)$ rather than
the entire error function.

\subsection{Sensitivity-Aware Bit Allocation}
\label{sec:sensitivity-weighting}

Following Observation~3, Eq.~\eqref{eq:joint-score} weights predicted error by layer sensitivity and relative token importance.

\paragraph{Layer and token sensitivity.}
We average Fisher sensitivity (Eq.~\eqref{eq:fisher-sensitivity}) over profiling tokens to obtain $\bar{F}_l$. A lightweight ridge regression predicts log token sensitivity relative to the document mean at each layer, using position, routing, hidden-state, and attention features.

Given the predicted log-relative sensitivity
$\hat{y}_{t,l}$, our system computes

\begin{equation}
  u_{t,l}
  =
  \exp\left[
    \gamma\,\mathrm{clip}(\hat{y}_{t,l})
  \right],
  \qquad
  w_{t,l}
  =
  \frac{u_{t,l}}{n_{t,l}},
  \label{eq:token-importance}
\end{equation}

where clipping and $\gamma$ control the dynamic
range of token importance, and normalization by
$n_{t,l}$ preserves the relative scale of layer
sensitivity.

During prefill, $n_{t,l}$ is the mean importance
over all prompt tokens at the current layer.
During decode, our system uses a running mean
with an offline prior:

\begin{equation}
  n_{t,l}
  =
  \frac{
    32\mu_l+\sum_{i<t}u_{i,l}
  }{
    32+t
  },
  \label{eq:decode-norm}
\end{equation}

where $\mu_l$ is the offline-profiled mean importance
and $t$ counts positions from the start of the prompt.

\begin{algorithm}[t]
  \caption{Runtime configuration selection in our system.}
  \label{alg:overall}
  \algrenewcommand\algorithmicrequire{\textbf{Input:}}
  \algrenewcommand\algorithmicensure{\textbf{Output:}}
  \begin{algorithmic}[1]
    \Require Hidden states $\{x_t\}_{t\in\mathcal{T}}$,
    runtime features, layer $l$, inference phase,
    offline profiles, budget state $(S,C,R_l)$
    \Ensure Configurations $\{c_t^\star\}$,
    bit-widths $\{\mathbf{b}_t^\star\}$, updated budget state
    \State $\lambda\gets\lambda^\star\exp((S-C)/\eta_{\mathrm{phase}})$
    \State $\{(\mathcal{E}_t,g_t)\}\gets\Call{RouterTop8}{\{x_t\}}$
    \State $\{(F_{t,l}^{\mathrm{eff}},w_{t,l})\}\gets\Call{PhaseSensitivity}{\text{features},l,\text{phase}}$
    \ForAll{$t\in\mathcal{T}$}
      \ForAll{$c\in\mathcal{C}$}
        \State $\mathbf{b}_t(c)\gets\Call{AssignBits}{c,\mathcal{E}_t,g_t,\hat{s}_l}$
        \State $\hat{E}_{M,t}(c)\gets\Call{PredictError}{x_t,\mathcal{E}_t,g_t,c,\mathbf{b}_t(c)}$
        \State $L_{t,l}(c)\gets F_{t,l}^{\mathrm{eff}}w_{t,l}\hat{E}_{M,t}(c)$
      \EndFor
      \State $c_t^\star\gets\arg\min_{c\in\mathcal{C}}[L_{t,l}(c)+\lambda\,\mathrm{bits}(c)]$
    \EndFor
    \If{prefill}
      \State $B_l^{\mathrm{cap}}\gets\Call{LayerCap}{R_l,l}$
      \If{$\sum_t\mathrm{bits}(c_t^\star)>B_l^{\mathrm{cap}}$ or $l=L-1$}
        \State $\{c_t^\star\}\gets\Call{LowerHullAllocate}{\{L_{t,l}(c)\},B_l^{\mathrm{cap}}}$
      \EndIf
      \State $R_{l+1}\gets R_l-\sum_t\mathrm{bits}(c_t^\star)$
    \EndIf
    \State $(S,C)\gets(S+\sum_t\mathrm{bits}(c_t^\star),C+|\mathcal{T}|\hat{m}_l)$
    \State $\mathbf{b}_t^\star\gets\mathbf{b}_t(c_t^\star)$ for all $t$
  \end{algorithmic}
\end{algorithm}

\paragraph{Generation-oriented prefill sensitivity.}
Following Observation~4, we split profiling sequences into prompts and continuations and retain only generation-relevant prediction losses:

\begin{equation}
  F_{t,l}^{\mathrm{mask}}
  =
  \frac{1}{R}
  \sum_{r=1}^{R}
  \left\lVert
    \nabla_{h_{t,l}}
    \sum_{j\in\mathcal{G}}\ell_j^{(r)}
  \right\rVert_2^2,
  \label{eq:masked-sensitivity}
\end{equation}

where $\mathcal{G}$ denotes prediction positions
whose targets are the second and subsequent
continuation tokens.
Here, $\ell_j^{(r)}$ is the next-token cross-entropy loss
at prediction position $j$ for the $r$-th sampled label set.

We compute separate layer sensitivities and fit token-importance predictors for intermediate prompt positions.

The effective layer sensitivity is
\begin{equation}
  F_{t,l}^{\mathrm{eff}} =
  \begin{cases}
    \bar{F}_l^{\mathrm{mask}}, & \text{intermediate prompt},\\
    \bar{F}_l, & \text{otherwise},
  \end{cases}
  \label{eq:effective-sensitivity}
\end{equation}
where $\bar{F}_l^{\mathrm{mask}}$ is the average masked
sensitivity of intermediate prompt positions.
Our system uses the corresponding token-importance
predictor in each case.
The final prompt position retains conventional
sensitivity estimates because its prediction
initiates generation.

At the final MoE layer, intermediate prompt positions
have zero masked sensitivity because their outputs
do not affect subsequent generation.
The quality-loss term is therefore zero, so
our system selects a minimum-cost configuration.

\subsection{Phase-Aware Budget Control}
\label{sec:budget-control}

The budget controller regulates cumulative bit usage through phase-specific feedback.

\paragraph{Feedback-driven bit allocation.}
For each target $\bar{B}$, offline calibration determines $\lambda^\star$ and expected per-layer usage $\hat{m}_l$ separately for prefill and decode. Over completed decisions $\mathcal{D}_s$, we track actual usage $S=\sum_{(t,l)\in\mathcal{D}_s}\mathrm{bits}(c^\star_{t,l})$ and reference usage $C=\sum_{(t,l)\in\mathcal{D}_s}\hat{m}_l$, separately for prefill and decode. Layer-specific references preserve nonuniform allocation. The controller updates:

\begin{equation}
  \lambda
  =
  \lambda^\star
  \exp\left(
    \frac{S-C}{\eta}
  \right),
  \label{eq:lambda-feedback}
\end{equation}

where $\eta$ controls feedback strength.
Following the form of dual mirror descent
~\cite{balseiro2020dualmirror},
this update favors lower-cost configurations when
usage exceeds the reference and higher-cost
configurations otherwise.

\paragraph{Decode budget control.}
For $L$ MoE layers, decode uses $\eta_{\mathrm{decode}}=32L\bar{B}$ to tolerate short-term fluctuations while regulating average usage.

\paragraph{Prefill budget control.}
Given a prompt of length $P$, the controller enforces
a total nominal prefill budget of
$B_{\mathrm{prefill}}=PL\bar{B}$.
It uses the same feedback mechanism with
$\eta_{\mathrm{prefill}}=P\bar{B}$, together with
a layer-level feasibility constraint.

Let $R_l$ denote the remaining budget before layer
$l$, indexed from $0$ to $L-1$, with
$R_0=B_{\mathrm{prefill}}$.
Given minimum and maximum configuration costs of
4 and 24, the layer budget is capped at

\begin{equation}
  B_l^{\mathrm{cap}}
  =
  \min\left(
    24P,\,
    R_l-4P(L-l-1)
  \right),
  \label{eq:prefill-layer-cap}
\end{equation}

reserving the minimum feasible budget for all
remaining layers.

If Eq.~\eqref{eq:joint-score} exceeds this cap, or at the final layer, we retain each token's lower convex hull of bit cost versus quality loss. Starting from minimum-cost configurations, we greedily apply feasible next-hull upgrades maximizing quality improvement per additional bit, $(L_{t,l}(c_i)-L_{t,l}(c_j))/(\mathrm{bits}(c_j)-\mathrm{bits}(c_i))$, until no beneficial feasible upgrade remains. This enforces the nominal prefill budget before weight sharing (\S\ref{sec:shared-prefill}).

\section{Implementation}
\label{sec:implementation}

We implement our system by extending llama.cpp~\cite{llamacpp}
to support runtime configuration selection
and storage-backed expert execution.

Configuration selection, error prediction, and budget
control are shared across platforms.
On Jetson Orin Nano, configuration kernels and expert
execution run on the GPU with CUDA; on Pixel 11,
the same steps run on the CPU backend
(Table~\ref{tab:platforms}).

\paragraph{Incremental expert loading.}
We adopt AnyBCQ~\cite{park2026anybcq},
which shares weight bit-planes across precisions.
Each expert is stored as a 2-bit base part with
incremental extensions for 3- and 4-bit execution.
The runtime caches individual weight parts in DRAM
and retrieves only the required
missing parts from storage, enabling weight reuse
across precisions and translating dynamic precision
selection into I/O savings.

\paragraph{Low-overhead runtime execution.}
On Jetson, the runtime evaluates candidate configurations on
the GPU immediately after routing, reusing input
projections and collecting attention statistics
within the flash-attention kernel~\cite{dao2022flashattention}.
The host runtime retrieves the selected weight parts
and constructs an execution plan.
Custom mixed-precision kernels execute experts with
different bit-widths within a single kernel launch,
followed by weighted aggregation and
configuration-specific output calibration.

\paragraph{Pixel implementation.}
On Pixel 11, we use the llama.cpp CPU
backend with five threads pinned to the performance
cores. Configuration kernels are ported to FP32 CPU
code, attention statistics are collected inside the
CPU flash-attention operator, and NEON BCQ kernels
execute mixed-precision experts in a single operator.
Expert parts are read from UFS with direct I/O into
a host-memory cache of the same size as on Jetson.

\paragraph{Shared prefill.}
\label{sec:shared-prefill}
During prefill, the runtime aggregates expert requests
across prompt tokens at each layer and loads each
expert at its highest requested precision.
It then reuses these weights to expand individual
token configurations, restoring skipped experts from
their original top-8 sets and increasing precisions
using the weight parts already requested.
This helps preserve model quality without increasing
the requested weight volume.
Output calibration parameters are fitted offline
for all configurations that shared prefill can produce,
including those with seven or eight experts.

\begin{table}[t]
    \centering
    \caption{Hardware and software configurations.}
    \label{tab:platforms}
    \begin{tabular*}{\columnwidth}{@{\extracolsep{\fill}}lll@{}}
        \toprule
        & \textbf{Jetson Orin Nano}
        & \textbf{Pixel 11} \\
        \midrule
        SoC
            & NVIDIA Orin
            & Google Tensor G6 \\
        CPU
            & 6-core Cortex-A78AE
            & 7-core Arm C1 \\
        GPU
            & 1024-core Ampere
            & PowerVR CXTP \\
        Memory
            & 8 GB LPDDR5
            & 12 GB LPDDR5 \\
        Storage
            & 1 TB NVMe SSD
            & 512 GB Zoned UFS \\
        \midrule
        OS
            & Ubuntu 22.04
            & Android 17 \\
        SDK
            & JetPack 6.2.1
            & Android NDK r30 \\
        Backend
            & CUDA 12.6
            & CPU (Arm NEON) \\
        \bottomrule
    \end{tabular*}
\end{table}

\section{Evaluation}
\label{sec:evaluation}

We evaluate the model quality and inference efficiency
of our system on mobile devices, its effectiveness
across models and memory capacities, and the
contributions and runtime costs of its design.

\subsection{Experimental Setup}
\label{sec:eval-method}

\begin{table*}[t]
\centering
\caption{Model quality (\%) across bit budgets.
Parentheses indicate accuracy loss (pp) from BF16;
bold denotes the best accuracy within each budget group.}
\label{tab:accuracy}

\begin{tabular*}{\textwidth}{@{\extracolsep{\fill}}llrrrrrrr@{}}
\toprule
Bit Range & Method & Target & Decode & MMLU & ARC-Challenge &
GSM8K & MBPP & Average (Loss) \\
\midrule
$\leq 8$
 & Ours ($\bar{B}=8$)
 & 8 & 7.65
 & \textbf{78.82} & \textbf{52.34}
 & \textbf{87.50} & \textbf{77.23}
 & \textbf{73.97} (3.02) \\
 & Static-$K^*$ + DPA ($\bar{B}=8$)
 & 8 & 8.00
 & 78.21 & 48.24 & 83.01 & 65.63
 & 68.77 (8.23) \\
\midrule
8--10
 & Ours ($\bar{B}=10$)
 & 10 & 9.56
 & 78.42 & \textbf{52.15}
 & \textbf{88.87} & \textbf{81.70}
 & \textbf{75.28} (1.71) \\
 & Static-$K^*$ + DPA ($\bar{B}=10$)
 & 10 & 10.00
 & \textbf{78.53} & 48.63 & 83.20 & 77.68
 & 72.01 (4.98) \\
\midrule
10--12
 & Ours ($\bar{B}=12$)
 & 12 & 11.53
 & \textbf{79.24} & \textbf{53.71}
 & \textbf{88.09} & \textbf{81.70}
 & \textbf{75.68} (1.31) \\
 & Static-$K^*$ + DPA ($\bar{B}=12$)
 & 12 & 12.00
 & 78.61 & 52.15 & 83.79 & 78.13
 & 73.17 (3.83) \\
\midrule
16--19
 & Uniform 2-Bit
 & 16 & 16.00
 & 74.33 & 52.54 & 78.52 & 72.32
 & 69.43 (7.57) \\
 & EdgeMoE
 & -- & 16.61
 & \textbf{75.82} & 53.91
 & \textbf{79.88} & \textbf{74.11}
 & \textbf{70.93} (6.07) \\
 & ProQuant
 & -- & 18.14
 & 75.11 & \textbf{56.64} & 72.46 & 73.21
 & 69.36 (7.64) \\
\midrule
24--32
 & Uniform 3-Bit
 & 24 & 24.00
 & 79.19 & 54.30 & \textbf{89.06} & 81.70
 & 76.06 (0.94) \\
 & DyMoE
 & 24 & 24.00
 & 78.66 & 51.17 & 87.70 & 80.36
 & 74.47 (2.53) \\
 & CECAR
 & -- & 25.00
 & \textbf{79.66} & 53.13 & 82.23 & 78.13
 & 73.28 (3.71) \\
 & MoE-APEX
 & -- & 26.24
 & 79.11 & \textbf{55.08}
 & 88.28 & \textbf{84.38}
 & \textbf{76.71} (0.29) \\
 & Uniform 4-Bit
 & 32 & 32.00
 & 79.27 & 53.71 & \textbf{89.06} & 83.48
 & 76.38 (0.62) \\
\midrule
--
 & BF16
 & 128 & 128.00
 & 79.44 & 56.25 & 89.26 & 83.04
 & 77.00 \\
\bottomrule
\end{tabular*}
\end{table*}

\paragraph{Models and platforms.}
We primarily evaluate Qwen3-30B-A3B~\cite{yang2025qwen3}
on two memory-constrained devices: NVIDIA Jetson Orin
Nano (Nano) and Google Pixel 11 (Pixel)
(Table~\ref{tab:platforms}).
We additionally evaluate DeepSeek-V2-Lite~\cite{deepseekai2024deepseekv2}
to assess generalization across models.
Model quality is evaluated on an NVIDIA H200 using
the same configurations as on the mobile devices.
We cross-validate the results on Nano using a subset
of inputs and confirm identical outputs.

\paragraph{Configurations and baselines.}
We evaluate our system at target bit budgets
$\bar{B}\in\{8,10,12\}$.
We compare against conventional uniform quantization
and representative MoE optimization methods,
including recent state-of-the-art approaches:

\begin{figure*}[t]
    \centering
    \includegraphics[width=\textwidth]
        {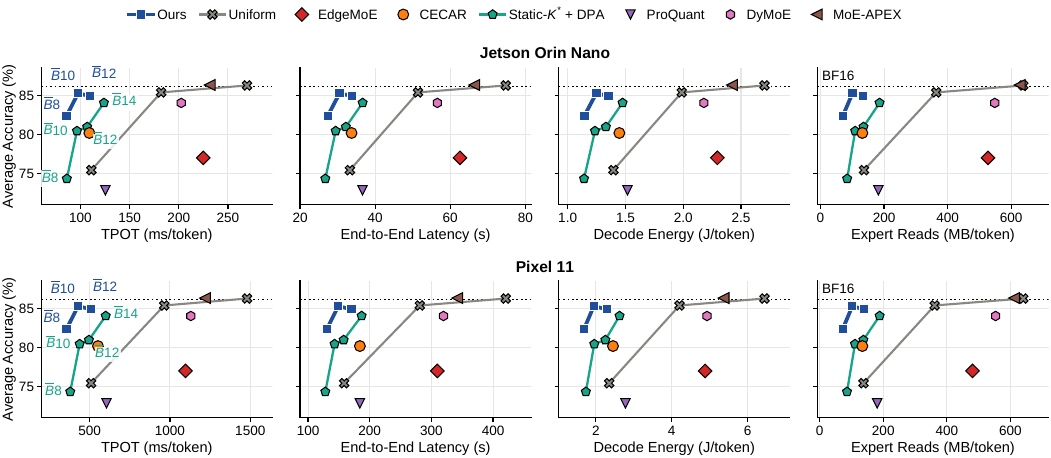}
    \caption{Quality--efficiency trade-offs on Jetson Orin Nano and Pixel 11. Accuracy is averaged over the generation-based
benchmarks (GSM8K and MBPP). Labels indicate target bit budgets.}
    \label{fig:main}
    \Description{Eight scatter plots comparing
    GSM8K and MBPP accuracy against TPOT,
    request latency, decoding energy, and expert
    storage reads on two devices.}
\end{figure*}

\begin{itemize}
  \setlength{\itemsep}{4pt}
  \setlength{\parsep}{2pt}
  \setlength{\partopsep}{2pt}

  \item \textbf{Uniform 2-Bit, 3-Bit, and 4-Bit}
  use uniformly quantized expert weights at the
  respective bit-widths with the default expert count.

  \item \textbf{EdgeMoE}~\cite{yi2025edgemoe}
  employs mixed-precision expert quantization
  and offloading for on-device MoE inference.

  \item \textbf{CECAR}~\cite{kim2026cecar}
  exploits cache-aware expert routing to improve
  expert locality.

  \item \textbf{Static-$K^*$ + DPA}
  adapts DPA-MoE~\cite{kim2026dpamoe} to dynamically
  allocate expert precisions with a fixed expert count.
  For each target budget, we use the expert count that
  empirically achieves the highest accuracy
  ($K^*=3,4,5,5$ at $\bar{B}=8,10,12,14$,
  respectively). We additionally include $\bar{B}=14$ in the
  quality--efficiency comparison.

  \item \textbf{ProQuant}~\cite{chen2026proquant}
  jointly optimizes expert pruning and mixed-precision
  allocation offline. We use its 2-bit average
  expert storage precision.

  \item \textbf{DyMoE}~\cite{huang2026dymoe}
  dynamically prioritizes experts with depth-aware
  precision scheduling. We use its 4/0 configuration,
  retaining critical experts at 4-bit precision
  and skipping sub-critical experts.

  \item \textbf{MoE-APEX}~\cite{tang2026moeapex}
  uses adaptive expert precision and skipping
  for efficient expert offloading.
\end{itemize}

All quantized methods use the same AnyBCQ weight
bank~\cite{park2026anybcq}.
We use a 2~GB expert cache on both devices,
with each method's own caching policy where applicable
and expert LRU otherwise.
We enable shared prefill
(\S\ref{sec:implementation})
for our approach, Static-$K^*$ + DPA, and MoE-APEX.
For the other methods, shared prefill does not change
the executed experts or their bit-widths.

\paragraph{Metrics and workloads.}
We evaluate model quality on four benchmarks:
MMLU~\cite{hendrycks2021mmlu} (1,000 questions),
ARC-Challenge~\cite{clark2018arc} (512, normalized accuracy),
GSM8K~\cite{cobbe2021gsm8k} (512, strict match), and
MBPP~\cite{austin2021mbpp} (224, pass@1).
We report the equally weighted average across benchmarks.
For MMLU, we sample 17 or 18 questions per subject
and weight subject-level accuracies by their full
test-set sizes.
We disable thinking mode for Qwen3 and compute 95\% confidence intervals (CIs) for accuracy
differences using paired bootstrap resampling with
10,000 replicates~\cite{koehn2004significance}.

For system measurements, we use GSM8K and MBPP
because they involve autoregressive generation.
Each method greedily generates 256 tokens per
sampled prompt regardless of EOS.
We report time per output token (TPOT),
end-to-end request latency, decoding energy per token,
and expert storage reads per decoded token.

\subsection{Model Quality}
\label{sec:eval-quality}

Table~\ref{tab:accuracy} summarizes model quality
across bit budgets.
While BF16 uses 128 bits per token and layer,
our system operates at $\bar{B}=8,10,12$ with
average accuracy losses of only 3.02, 1.71, and
1.31 percentage points (pp), respectively.

At matched target budgets, our system achieves
2.52--5.20~pp higher average accuracy than
Static-$K^*$ + DPA, despite its empirically
optimized fixed expert count, with all paired
95\% CIs excluding zero.
The gains increase as the budget decreases,
highlighting the importance of adapting both
expert count and precision under tight budgets.

At $\bar{B}=12$, our system achieves accuracy
within 0.70~pp of uniform 4-bit while using
64.0\% fewer decode bits (11.53 vs.~32).
It also outperforms uniform 2-bit by 6.26~pp
while using fewer decode bits.

Our system also achieves a favorable quality--bit
cost trade-off over existing methods based on
mixed-precision quantization (EdgeMoE),
offline pruning and quantization (ProQuant),
cache-aware routing (CECAR), and depth-aware
expert prioritization (DyMoE).
At $\bar{B}=10$, our system achieves
0.81--5.93~pp higher average accuracy than these
methods while using 42.5--61.8\% fewer decode bits.
Compared with MoE-APEX, which adaptively adjusts
expert precision and skips experts, our system
at $\bar{B}=12$ achieves accuracy within 1.03~pp
with 56.1\% fewer decode bits.

\subsection{Inference Efficiency}
\label{sec:eval-main}

\paragraph{Decoding performance.}
Figure~\ref{fig:main} shows the quality--efficiency
trade-offs on Nano and Pixel, with accuracy averaged
over GSM8K and MBPP.
Across $\bar{B}=8,10,12$, our system achieves
2.45--3.14$\times$ decoding speedups over uniform
4-bit on Nano and 2.91--4.15$\times$ on Pixel.

At matched budgets, our system achieves
3.93--8.05~pp higher accuracy than Static-$K^*$ + DPA,
with TPOT differing by at most 2.9\% on Nano
and 6.0\% on Pixel.
Jointly adapting expert count and precision thus
improves model quality over an empirically optimized
fixed count at comparable decoding latency.

Compared with CECAR, which exploits expert locality,
our system at $\bar{B}=10$ achieves 5.11~pp higher
accuracy while reducing TPOT by 10.5\% on Nano
and 22.5\% on Pixel.
Compared with MoE-APEX, which adaptively adjusts
expert precision and skips experts, our system
at $\bar{B}=12$ achieves 2.11$\times$ and
2.40$\times$ decoding speedups on Nano and Pixel,
respectively, with only 1.44~pp lower accuracy.
These comparisons highlight the benefits of explicitly
balancing expert count and precision.

\paragraph{End-to-end performance.}
For 256-token generation, our system achieves
2.21--2.73$\times$ and 2.47--3.22$\times$
speedups over uniform 4-bit on Nano and Pixel,
respectively.
At matched budgets, higher prefill latency leads
to 2.4--5.0\% and 2.0--8.0\% longer request latency
than Static-$K^*$ + DPA on Nano and Pixel,
respectively.

However, joint optimization enables comparable or higher accuracy at a
lower bit budget.
At $\bar{B}=10$, our system achieves higher accuracy
than Static-$K^*$ + DPA at $\bar{B}=14$
(85.28\% vs.~84.04\%).
It reduces TPOT by 21.2\% on Nano and 28.7\% on Pixel,
with request latency reductions of 16.7\% and 20.3\%,
respectively.
Thus, the quality gains from joint optimization
translate into latency savings at comparable
model quality.

\paragraph{Energy efficiency.}
Relative to uniform 4-bit, our system reduces
decoding energy per token by 49.9--57.7\% on Nano
and 64.5--73.8\% on Pixel.
At $\bar{B}=10$, it consumes 13.8\% and 20.7\%
less decoding energy than CECAR on Nano and
Pixel, respectively, while achieving higher accuracy.
At $\bar{B}=12$, it uses 44.1\% and 57.4\% less
decoding energy per token than MoE-APEX on Nano and
Pixel, respectively.
At matched budgets, our system achieves higher
accuracy than Static-$K^*$ + DPA with decoding
energy differing by at most 2.8\% across both devices.

\paragraph{Expert storage reads.}
With the same 2~GB cache, our system at $\bar{B}=8$
reads only 70.1~MB and 72.7~MB of expert weights
per decoded token on Nano and Pixel, respectively,
compared with 638.1~MB and 640.4~MB for uniform
4-bit.
These reductions (9.10$\times$ and 8.81$\times$)
exceed the 4.18$\times$ reduction in decode bit cost.
Jointly reducing expert count and precision lowers
weight demand, while lower-precision weights can
increase effective cache capacity, further reducing
storage reads.

\paragraph{TPOT breakdown.}
We profile teacher-forced decoding on Nano using
four documents with 64-token continuations and
two runs per document.

\begin{figure}[t]
    \centering
    \includegraphics[width=\columnwidth]
        {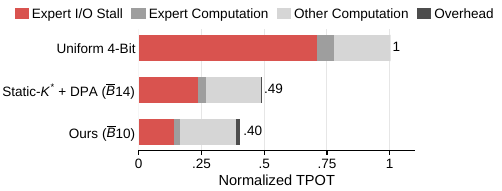}
    \caption{TPOT breakdown on Nano, normalized
    to uniform 4-bit.}
    \label{fig:tpot-breakdown}
    \Description{Stacked bars showing expert I/O
    stalls, expert computation, other computation,
    and runtime overhead for uniform 4-bit,
    Static-K* + DPA at B=14, and Ours at B=10.}
\end{figure}

As shown in Figure~\ref{fig:tpot-breakdown},
expert I/O stalls account for 71.1\% of TPOT
under uniform 4-bit.
Our system at $\bar{B}=10$ substantially reduces
both expert I/O stalls and expert computation time.
Compared with Static-$K^*$ + DPA at comparable
accuracy ($\bar{B}=14$), our system further reduces
expert I/O stalls through joint optimization.
These savings outweigh the runtime decision overhead,
with reduced I/O stalls being the primary source
of decoding speedups.

The consistent improvements across GPU-based
execution on Nano and CPU-based execution on
Pixel demonstrate the applicability of our approach
across different mobile execution environments.

\subsection{Caching and Prefetching}
\label{sec:eval-latency}

We evaluate our system under three settings:
no cache, a 2~GB LRU cache, and the same cache
with a one-layer-ahead oracle prefetcher using
an expert weight access trace recorded without
prefetching.
We use four C4 documents with 256-token
teacher-forced continuations and three runs
per document.

\begin{table}[t]
  \centering
  \caption{TPOT (ms/token) on Nano under different
  cache and prefetch settings.}
  \label{tab:cache-prefetch}
  \begin{tabular*}{\columnwidth}
    {@{\extracolsep{\fill}}lrrrr@{}}
    \toprule
    \multirow{2}{*}{Setting}
      & \multirow{2}{*}{\shortstack{Uniform\\4-Bit}}
      & \multicolumn{3}{c}{Ours} \\
    \cmidrule(l){3-5}
      & & $\bar{B}=8$ & $\bar{B}=10$ & $\bar{B}=12$ \\
    \midrule
    No Cache & 423.7 & 149.4 & 171.2 & 192.2 \\
    LRU Cache & 234.8 & 82.9 & 93.7 & 103.7 \\
    LRU + Oracle Prefetch
      & 189.0 & 62.6 & 68.4 & 74.8 \\
    \bottomrule
  \end{tabular*}
\end{table}

Table~\ref{tab:cache-prefetch} shows that
our system achieves 2.20--2.84$\times$ decoding
speedups over uniform 4-bit without caching
and 2.27--2.83$\times$ with LRU caching.
The same LRU cache reduces expert reads by
76.2\% for our system at $\bar{B}=8$, compared
with 54.4\% for uniform 4-bit, consistent with
increased effective cache capacity.

Even with oracle prefetching, our system
achieves 2.53--3.02$\times$ decoding speedups
over uniform 4-bit.
Reducing expert weight demand thus complements
caching and prefetching, which avoid repeated
storage reads and overlap I/O with computation,
respectively.

\subsection{Generalization to Other Models}
\label{sec:eval-general}

\begin{figure}[t]
    \centering
    \includegraphics[width=\columnwidth]
        {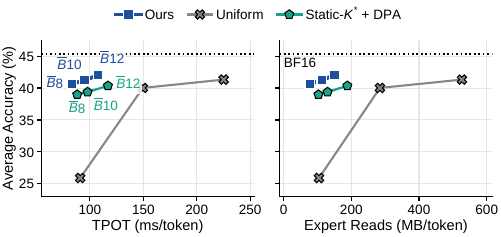}
\caption{Quality--efficiency trade-offs for
DeepSeek-V2-Lite on Nano (GSM8K and MBPP).}
    \label{fig:deepseek}
    \Description{GSM8K and MBPP accuracy versus TPOT
    and expert storage reads for DeepSeek-V2-Lite.}
\end{figure}

To assess model generalization, we evaluate
DeepSeek-V2-Lite, which activates six of 64 routed
experts per token in each of its 26 MoE layers.
We use the same 80 candidate configurations and
target bit budgets for routed experts, keeping
shared experts in BF16.

Figure~\ref{fig:deepseek} shows that our system
achieves 2.09--2.71$\times$ decoding speedups over
uniform 4-bit.
At matched budgets, it improves accuracy
over Static-$K^*$ + DPA by 1.66--1.86~pp while
reducing TPOT by 2.9--7.8\% and expert storage
reads by 13.3--24.2\%.
These results demonstrate that the benefits of
joint optimization extend to a different MoE
architecture with a different expert pool size,
routing width, and shared experts.

\subsection{Impact of Memory Constraints}
\label{sec:eval-robust}
\label{sec:eval-systems}

\begin{figure}[t]
    \centering
    \includegraphics[width=\columnwidth]
        {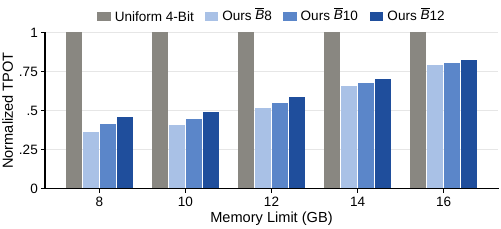}
    \caption{TPOT on Jetson AGX Orin, normalized to
    uniform 4-bit at each memory limit.}
    \label{fig:systems}
    \Description{Grouped bars showing normalized
    TPOT at memory limits from 8 to 16 GB.}
\end{figure}

We evaluate how the performance benefits of
our system over uniform 4-bit quantization vary
with available memory.
Using a Jetson AGX Orin (64~GB), we vary available
memory from 8 to 16~GB in 2~GB increments.
The corresponding expert cache sizes range from
2 to 10~GB.
All configurations use the same cache size and
LRU policy at each memory limit.
We measure teacher-forced decoding of 256 tokens
on four C4 documents, with three repetitions
per document.

Figure~\ref{fig:systems} shows that our system
consistently outperforms uniform 4-bit across
all memory limits.
The speedups are largest under tight memory
constraints, reaching 2.18--2.77$\times$ at
8~GB, and persist even at 16~GB
(1.21--1.27$\times$).
As available memory increases, the cache hit
rate of uniform 4-bit rises from 54.5\% to
96.9\%, reducing the potential for further
storage I/O savings.
These results highlight the particular value of
reducing expert weight demand under tight memory
constraints, where limited cache capacity makes
expert offloading more costly.

\subsection{Ablation Study}
\label{sec:eval-ablation}

We measure KL divergence from BF16 on 32 held-out
C4 documents, prefilling the first half of each
document and teacher-forcing the second half.
We average KL divergence over continuation
positions and across documents.
Shared prefill is disabled to isolate the effects
of configuration selection.

\paragraph{Benefits of joint optimization.}
We compare our system with two variants that
restrict its configuration space.
The fixed-count variant dynamically allocates
expert precisions using the empirically
best-performing fixed expert count for each budget
($K=3,4,5$ at $\bar{B}=8,10,12$, respectively).
The uniform-precision variant dynamically selects
both expert count and bit-width but assigns the
same bit-width to all selected experts within
each decision.
All other components remain unchanged.
Each variant independently calibrates its bit-cost
weight, with mean bit usage in each phase within
0.8\% of the target.

\begin{figure}[t]
    \centering
    \includegraphics[width=\columnwidth]
        {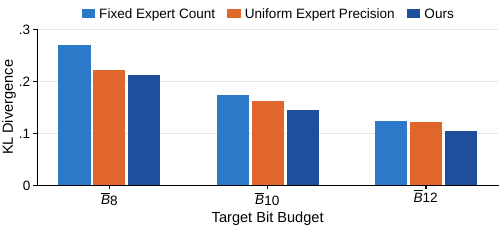}
    \caption{KL divergence under restricted and
    joint configuration selection.}
    \label{fig:ablation-oneaxis}
    \Description{KL divergence of our system and its
    fixed-count and uniform-precision variants
    at each target bit budget.}
\end{figure}

Figure~\ref{fig:ablation-oneaxis} shows that
our system reduces KL divergence by 14.8--21.6\%
relative to the fixed-count variant, demonstrating
the benefit of runtime count adaptation even
with an optimized fixed count.
Relative to the uniform-precision variant,
it reduces KL divergence by 4.5--13.6\%,
highlighting the benefit of heterogeneous
per-expert precision.
Together, these results support the joint
adaptation of expert count and precision.

\paragraph{Impact of individual components.}
We evaluate four cumulative optimization stages.
\textbf{Static-$K^*$ + DPA} dynamically allocates
expert precisions with an empirically optimized
fixed expert count.
\textbf{+ Joint Selection} jointly selects expert
count and precision under a fixed bit budget
for each token and layer.
\textbf{+ Sensitivity-Aware Allocation} incorporates
layer sensitivity and token importance to
adaptively allocate bits across layers and tokens.
\textbf{Ours (Full)} further incorporates
$\lambda$ feedback for budget control and
the prefill-specific sensitivity rule using
$F^{\mathrm{mask}}$.

\begin{figure}[t]
    \centering
    \includegraphics[width=\columnwidth]
        {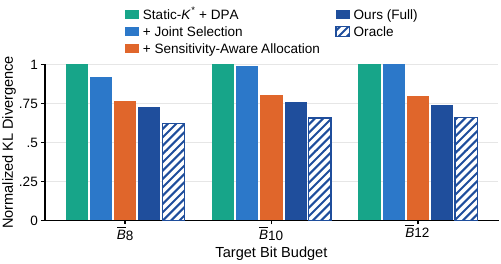}
\caption{Cumulative ablation normalized to
Static-$K^*$ + DPA at each budget.
Hatched bars denote the exact-error oracle.}
    \label{fig:ablation}
    \Description{Normalized KL divergence across
    four cumulative optimization stages and
    an exact-error oracle.}
\end{figure}

Figure~\ref{fig:ablation} shows that joint selection
alone provides limited gains under a fixed
per-decision bit budget.
Sensitivity-aware allocation enables more effective
use of the expanded configuration space, reducing
KL divergence by a further 16.6--20.6\%.
The full system achieves a 24.3--27.2\% reduction
relative to Static-$K^*$ + DPA, highlighting
the complementary roles of joint selection and
adaptive budget allocation.

\paragraph{Effectiveness of the error predictor.}
We compare against an oracle that uses exact
layer-output errors instead of predictions,
with an independently calibrated bit-cost weight.
Our system captures 70.5--75.8\% of the oracle's
KL reduction over Static-$K^*$ + DPA.

\subsection{Runtime Overhead}
\label{sec:eval-overhead}

We profile configuration selection and
attention-statistics collection on Nano and Pixel
at $\bar{B}=8,10,12$.
Decision costs remain nearly constant at
4.62~ms/token on Nano and range from
10.54 to 11.10~ms/token on Pixel, accounting for
4.41--5.57\% and 2.46--3.36\% of the corresponding
uninstrumented TPOT, respectively.
The exported decision tables and score-correction
MLP parameters occupy 93.9~MB and 0.47~MB,
respectively.

\section{Related Work}
\label{sec:related-work}

\paragraph{Expert offloading.}
Existing MoE offloading systems reduce expert transfer
overhead through caching and prefetching by exploiting
expert activation patterns~\cite{eliseev2023fast,xue2024moe,
song2024promoe,liu2026step,zhong2025hybrimoe,hwang2024pregated,
du2024sida,fang2026fate}.
SliceMoE~\cite{choi2026slicemoe} further enables
bit-slice-grained expert caching.
Recent systems adapt expert execution to cache
residency~\cite{tang2026moeapex,zhu2026smoe,kim2026cecar}:
MoE-APEX~\cite{tang2026moeapex} reduces cache-miss
overhead through adaptive expert precision and skipping,
while SMoE~\cite{zhu2026smoe} and
CECAR~\cite{kim2026cecar} employ cache-aware routing.
Rather than adapting to cache residency, our approach
optimizes expert count and precision based on their
predicted impact on model quality under a shared bit
budget, complementing caching and prefetching by
reducing expert weight demand itself.

\paragraph{Adaptive expert activation.}
Prior work dynamically adjusts expert counts based on
routing scores, activation thresholds, or learned
routing mechanisms~\cite{huang2024harder,zeng2024adamoe,
lu2024notall,yue2025adak,yang2024xmoe,jin2025moepp}.
AdapMoE~\cite{zhong2024adapmoe} and
Alloc-MoE~\cite{liu2026alloc} further exploit
layer sensitivity to adapt expert activation.
LDA~\cite{kim2026distribution} mitigates distribution
shifts introduced by expert skipping through output
calibration.
Rather than adapting expert count alone, we
explicitly explore the trade-off between more
low-precision and fewer high-precision experts,
accounting for configuration-dependent
post-calibration errors.

\paragraph{Mixed-precision MoE inference.}
EdgeMoE~\cite{yi2025edgemoe},
MxMoE~\cite{duanmu2025mxmoe}, and
GEMQ~\cite{deng2026gemq} assign expert precisions offline.
ProQuant~\cite{chen2026proquant} jointly optimizes expert
pruning and precision during offline model compression,
while MC-MoE~\cite{huang2025mcmoe} and
EAC-MoE~\cite{chen2025eacmoe} combine offline
mixed-precision quantization with runtime expert pruning.
Other approaches adapt precision during
inference~\cite{wei2026matmoe,lin2026pagedmoe,
chu2025dynaexq,zheng2026dynamo,wang2025d2moe,
kim2026dpamoe,huang2026dymoe}:
D2MoE~\cite{wang2025d2moe} employs a learned precision
router, DPA-MoE~\cite{kim2026dpamoe} dynamically
allocates precision to a fixed number of experts,
and DyMoE~\cite{huang2026dymoe} combines runtime
precision adaptation with depth-dependent expert
retention schedules.
Multi-precision representations~\cite{park2024anyprecision,
nair2025matquant,park2026anybcq} such as
AnyBCQ~\cite{park2026anybcq} enable efficient access
to expert weights at different precisions.

Unlike approaches that optimize expert configurations
offline or constrain runtime adaptation through fixed
expert counts, retention schedules, or cache residency,
our system jointly optimizes expert count and per-expert
precision at runtime for each token and MoE layer under
a shared average bit budget. Post-calibration error
prediction and phase-aware sensitivity estimation
enable quality-aware bit allocation.

\section{Conclusion}
\label{sec:conclusion}

This paper presented an on-device MoE inference
system that jointly optimizes expert count and per-expert
precision at runtime under a shared average bit budget.
Our system combines calibration-aware error prediction,
phase-aware sensitivity estimation, and online budget control
to reduce expert weight demand while preserving model quality.
Compared with dynamic precision allocation using empirically
optimized fixed expert counts, we improve accuracy
by 5.61~pp on average over GSM8K and MBPP at matched budgets
$\bar{B}=8,10,12$, and reduce decoding latency by 25.0\%
on average at comparable accuracy. Compared with MoE-APEX, we achieve an
average decoding speedup of 2.25$\times$ and 50.7\% lower
decoding energy per token across two mobile devices, with
only a 1.44 pp accuracy reduction. These benefits extend
across different MoE architectures and memory capacities.

\bibliographystyle{ACM-Reference-Format}
\bibliography{references}

\end{document}